# Pump modeling of a thin-disk $Yb^{3+}$:YAG active element with a beveled side surface: absence of parasitic lasing

I.R. Khairulin, M.R. Volkov, E.A. Perevezentsev, A.I. Gorokhov, I.B. Mukhin

*A.V. Gaponov-Grekhov Institute of Applied Physics of the Russian Academy of Sciences, 603950 Nizhny Novgorod, Russia*

A theoretical model is proposed for describing the pumping of a thin-disk $Yb^{3+}$:YAG active element with a beveled side surface taking into account the generation of amplified spontaneous emission. A condition of the absence of parasitic lasing is derived, which relates the geometric dimensions of the active element and the parameters of the pump radiation at a wavelength of 940 nm to the maximum attainable gain coefficient of radiation at a wavelength of 1030 nm. It is shown that for bevel angles from $33^{o}$ to $56^{o}$ and larger than $66^{o}$, the beveled region of the active element does not attenuate the amplified spontaneous emission, and the thin-disk active element can be used as an amplifier only under the condition that unpumped regions exist. At the same time, for bevel angles from $56^{o}$ to $66^{o}$ and smaller than $33^{o}$, the side surface of the active element attenuates the amplified spontaneous emission, which makes it possible to use the thin-disk active element as an amplifier at any pump filling factor. It is shown that the proposed theoretical model is in qualitative agreement with experimental data. Moreover, if the nonuniformity of the pump radiation inside the active element is below 10%, the theoretically obtained dependences are quantitatively close to the experimental ones.

## 1. Introduction

One of the most promising laser sources with high average power and high beam quality is the $Yb^{3+}$:YAG laser with disk-shaped active element, which combines the advantages of diode pumping and efficient heat removal [1]; owing to this, it is widely used in various research and industrial applications. In particular, the unique properties of $Yb^{3+}$:YAG make it possible to obtain short laser pulses with high power and high repetition rate [2-5], which opens up the possibility of using it as an active element in a laser driver for the implementation of a laser-driven (inertial) thermonuclear fusion [6].

In addition, the disk geometry of the active element currently makes it possible to obtain continuous-wave laser radiation with a power exceeding 10 kW while maintaining high beam quality [7]. This technology is readily scalable by combining many active elements in a single resonator [8], and, owing to the wide aperture, thin-disk active element exhibits high resistance to optical breakdown and is capable of amplifying laser pulses up to 1-100 mJ, where the chirped pulse amplification approach offers no evident advantages over direct amplification of pulses in the medium [9-11].

However, efficient energy storage in such active elements requires taking into account a number of effects that impose mutually contradictory requirements on the geometry of the element. On the one hand, the wide aperture of the thin-disk active element makes it possible to organize efficient heat removal from the active element. On the other hand, it leads to the effect of amplified spontaneous emission (ASE), which is generated due to the long path traveled by spontaneously emitted photons through the cross section of the active element. As a result, intense ASE exists inside the pumped region, which reduces the population inversion on the amplifying transition, thereby decreasing the gain coefficient of the medium and the stored energy, which can subsequently be transferred to the amplified radiation.

The most rigorous approach to describing the formation and influence of ASE consists in first-principles numerical modeling based on a system of rate equations for the excitation density and the intensities of the fields inside the active element [12-14]. In this case, for each point inside the active element, the ASE intensity at all wavelengths is calculated by integrating the flux of spontaneously emitted photons arriving from all directions taking into account its amplification. On the basis of this approach, the aforementioned works analyzed the influence of ASE on the stored energy and the attainable gain coefficient for various pump spot sizes and active element thicknesses, and also compared a simple thin-disk active element and a composite one at cryogenic temperatures.

Another approach consists in the analytical estimation of ASE, in which the ASE intensity is estimated from the flux of spontaneously emitted photons taking into account amplification at one or several points located along the vertical axis of symmetry of the thin-disk active element [15-18]. In this case, the influence of ASE on the rate equation for the population inversion is reduced to a decrease in the effective relaxation time, for which, under the assumption of a uniformly distributed gain, an explicit expression can be obtained. An original method for measuring this quantity was developed in [19]. It consists in exciting relaxation oscillations in a laser oscillator and constructing the resonance response curve, from which the effective relaxation time is calculated.

Various methods have been proposed for suppressing ASE, based on increasing the ASE losses upon reflection from one or another surface of the active element. Among them, one can highlight (a) the use of an absorbing cladding on the side face of the thin-disk active element [20], (b) the use of a composite active element, on the upper or lower face of which a layer of undoped material with a refractive index close to that of the active medium is located [21-24], and (c) the use of a multilayer mirror on the lower face of the active element with high refractive index, owing to which ASE rays propagating at large angles are subject of high losses [25]. In addition, in [26], it was proposed to make the side face of the thin-disk active element beveled at a certain angle, i.e., to shape the active element as a truncated cone. Owing to this, ASE rays propagating at angles larger than the angle of total internal reflection will, upon reflection from the conical surface, partially exit the active element, which leads to a decrease in the ASE intensity inside the active element. In a subsequent work [27], an experimental comparison of an element with a beveled surface and an element with a vertical side was carried out in terms of the effective population relaxation time. In a recent work [28], ray tracing in such an active element was calculated. In that case, the influence of the beveled surface on ASE was described in terms of the radiation escape efficiency, assuming that, at the side boundary, a ray is either completely reflected or completely exits the active element. However, the influence of the ASE rays on the dynamics of the population inversion was not taken into account.

In the present work, a semi-analytical model is proposed for describing the pumping of a thin-disk $Yb^{3+}$:YAG active element with a sloped surface taking into account the generation of ASE. Within this model, the ASE intensity is estimated based on the intensity of one most unfavorable ray, which is characterized by the highest roundtrip transmission coefficient on its path across the active element taking into account reflection from the inclined surface. Moreover, in contrast to [28], this model takes into account that the reflection of ASE rays obeys Fresnel's law, as well as the temporal dynamics of the population inversion on the amplifying transition. On the basis of the proposed model, the limitations imposed by parasitic lasing on the geometric dimensions of the thin-disk active element, its pumping parameters, as well as the achievable values of the gain coefficient of the active medium are analyzed. In addition, our work presents the experimental results with which the proposed theoretical model is in good agreement.

The paper is organized as follows. The Introduction is followed by Section 2, which describes the proposed theoretical model. In Section 3, we analyze the condition for the absence of parasitic lasing in a thin-disk active element with a sloped surface. Section 4 provides a description of the experiment and a comparison with the predictions of the proposed model. Section 5 presents the main results of the work, and the Appendix describes the method for calculating the transmission coefficient of ASE rays through the beveled region of the active element.

## 2. Theoretical model

Let us consider a disk active element of $Yb^{3+}$:YAG with a thickness of $h$ and a uniform doping level of $C_{Yb}$ (per cent), whose side surface is inclined at an angle of $\beta$ (Fig. 1). Let the radius of the upper face be denoted by $R$, and the radius of the lower face by $R_{ext}$. We assume that pump radiation in the form of a sequence of rectangular pulses with a peak power of $P_p$, a duration of $\Delta t_p$, and a repetition rate of $\nu_p$ is directed to the center of the active element. The pump intensity distribution over the radius is close to rectangular, the pump beam radius at the active element is $R_p$, and the pump radiation can pass through the active element $2M_p$ times due to reflections from the mirror at the lower surface of the disk and a system of mirrors located in front of it, where $M_p$ characterizes the number of reflections of the pump radiation from the mirror on the lower surface. In this case we assume the incidence angles of the pump radiation to be small, so that after each reflection from the system of mirrors the pump pulse falls on the active element normally to its upper surface and propagates strictly parallel to the $z$ axis. In addition, we assume that the back surface of the disk active element is mounted on a thermostat whose temperature is $T_{term}$, while the front surface of the disk is in air.

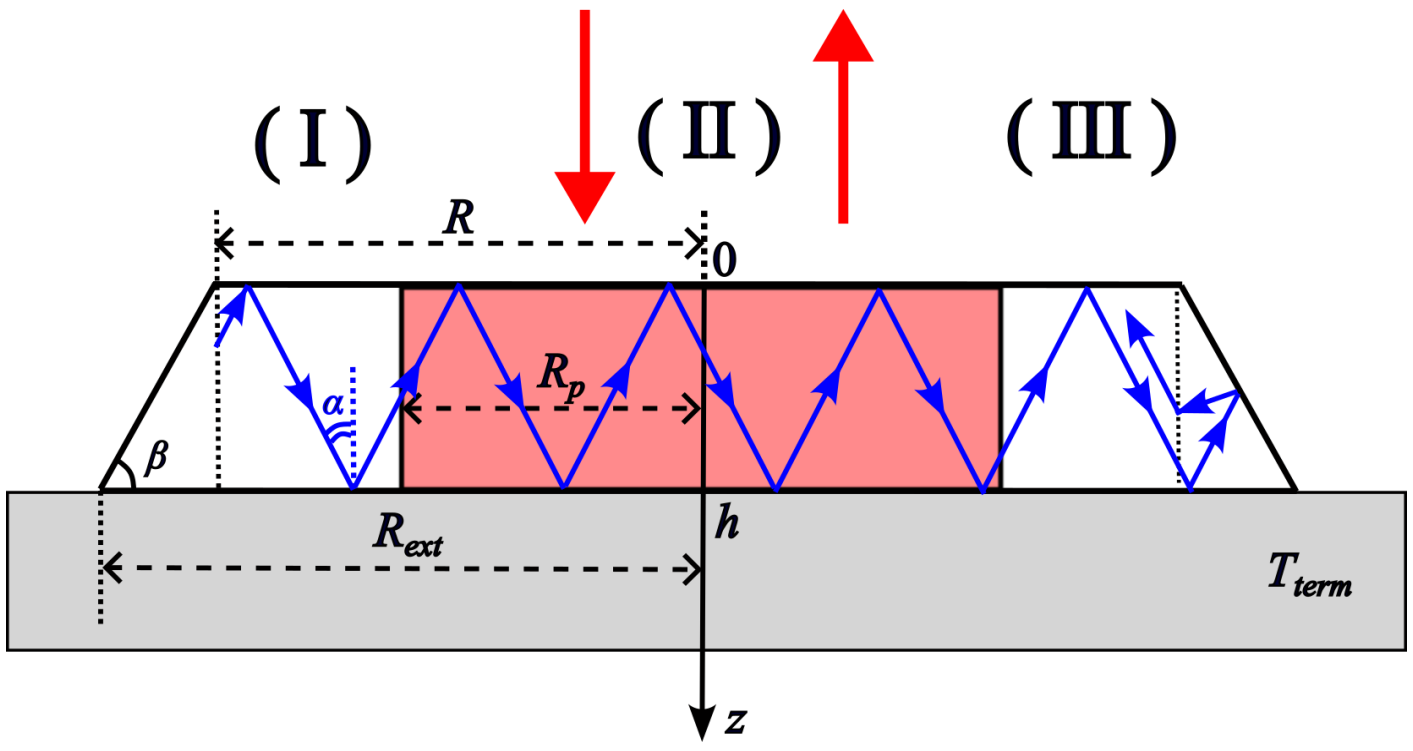

Fig. 1. Schematic of the considered problem statement for the description of pumping of a thin-disk $Yb^{3+}$:YAG active element with a sloped side surface. Here $h$ is the thickness of the active element, $R$ is the radius of its upper surface, $R_{ext}$ is the radius of its lower surface, $\beta$ is the sloped side surface angle, and $T_{term}$ is the thermostat temperature. The large red arrows conventionally denote the radiation of the forward and backward pump waves, and the pumped region of the disk is shaded in red. The blue arrows show the path of an ASE ray that propagates inside the active element at an angle of $\alpha$ and is used to estimate the magnitude of ASE intensity. The roman numerals denote the regions of the cylinder of radius $R$ that this ray traverses. The regions (I) and (III) inside the cylinder of radius $R$ in the plane of its vertical cross-section are unpumped, while region (II) is pumped.

Further, to evaluate the pumping efficiency of the disk active element, we make the following assumptions. First, we neglect the effect of heating on the emission and absorption cross sections of the active element under the action of a single pump pulse. In other words, when calculating the parameters of the active element, we assume the disk temperature to be constant and equal to the steady-state value reached under the action of a large number of pump pulses at the moment of arrival of a new pulse: $T = T_0$. Second, we neglect the variation of the pump transverse size $R_p$ inside the active element and assume that the upper-level population at the lasing transition $n_{up}$ is uniformly distributed inside the pumped region, while outside this region it is identically equal to zero. For a uniform doping level of $C_{Yb}$, this requires the pump radiation intensity inside the pumped region to be uniform. However, due to pump absorption inside the active element, as well as to the superposition of its forward and backward waves arising from reflections from the system of mirrors in front of the active element and from the mirror at its lower surface, the pump intensity $I_p$ turns out to be nonuniformly distributed along the propagation axis $z$ (see Fig. 1) even in the case of a uniform distribution of $n_{up}$. Summing the intensities of the forward and backward waves inside the pumped region, one can show that in this case $I_p(z)$ is given by the expression:

$$I_p(z) = -\frac{P_p}{\pi R_p^2} \cdot \frac{\text{ch}\left[a_p(z-h)\right]}{\text{sh}(a_p h)} \cdot \left(1 - e^{2M_p a_p h}\right), \tag{1}$$

where $a_p = N_t C_{Yb}\left[(\sigma_{abs,p} + \sigma_{em,p})n_{up} - \sigma_{abs,p}\right]$, $N_t = 1.38 \times 10^{20}$ $cm^{-3}$ is the concentration of vacancies for $Yb^{3+}$ ions in the YAG crystal, $\sigma_{abs,p}$ and $\sigma_{em,p}$ are the effective absorption and emission cross sections at the pump wavelength $\lambda_p = 940$ nm, given by the expressions [29, 30]

$$\begin{aligned} &\sigma_{abs,p} = \left(2.07 + 6.37e^{-\frac{T[\text{K}]-273}{288}}\right) \times 10^{-21} [\text{cm}^2], \\ &\sigma_{em,p} = \sigma_{abs,p} \exp\left[-(\hbar\omega_p - E_0)/(k_B T)\right], \end{aligned} \tag{2}$$

(here the temperature $T$ is measured in degrees Kelvin), $\omega_p = 2\pi c/\lambda_p$ is the frequency of the pump radiation with a wavelength of $\lambda_p = 940 \text{ nm}$, $c$ is the speed of light in vacuum, $\hbar$ is the reduced Planck constant, $E_0$ is the energy of the zero-phonon transition in $Yb^{3+}$ at a wavelength of 970 nm, and $k_B$ is the Boltzmann constant. It can be seen from (1) that $I_p(z)$ is a monotonically decreasing function with a maximum at the front surface of the active element $z = 0$. Thus, in order for the distribution of $n_{up}$ in the pumped region to be uniform, the pump intensity difference $\delta = \left(I_p(0) - I_p(h)\right)/I_p(0)$ should be negligibly small: $\delta < \delta_{crit} << 1$. Substituting expression (1) into this inequality, as well as introducing the pump transmission coefficient per single pass of the active element

$$K_p^{(h)} = \exp(a_p h) \tag{3}$$

taking into account that $K_p^{(h)} < 1$, we obtain that the pump transmission coefficient per single pass $K_p^{(h)}$ should satisfy the following double inequality:

$$\frac{1 - \sqrt{\delta_{crit}(2 - \delta_{crit})}}{1 - \delta_{crit}} < K_p^{(h)} < 1. \tag{4}$$

In what follows we take $\delta_{crit} = 0.1$ as the threshold value of $\delta$; as will be seen from a comparison with experimental data, this gives a reasonable estimate of the applicability limit of the approximation under consideration. In this case, $0.63 < K_p^{(h)} < 1$. In addition, to estimate the pump radiation intensity inside the active element, we use the following expression:

$$I_p^{(\Sigma)} = I_p(h/2) = \frac{P_p}{\pi R_p^2} \cdot \frac{\sqrt{K_p^{(h)}}\left(1 - K_p^{(h)2M_p}\right)}{1 - K_p^{(h)}}, \tag{5}$$

which corresponds to the pump intensity at the middle of the disk.

Thus, taking into account the assumptions made, the time dynamics of the upper-level population $n_{up}$ at the lasing transition inside the pumped region during the pump pulse is described by the equation:

$$\frac{dn_{up}}{dt} = -\frac{I_p^{(\Sigma)}}{\hbar\omega_p}\left[(\sigma_{abs,p} + \sigma_{em,p})n_{up} - \sigma_{abs,p}\right] - \frac{n_{up}}{\tau} - \left(\frac{dn_{up}}{dt}\right)_{ASE}, \tag{6}$$

where $\tau \approx 0.95$ ms is the characteristic time of spontaneous transitions from the upper levels to the lower ones in $Yb^{3+}$:YAG, and $\left(dn_{up}/dt\right)_{ASE}$ describes the effect of ASE on the time dynamics of the $n_{up}$ population at the lasing transition.

To calculate $\left(dn_{up}/dt\right)_{ASE}$, the formation of ASE inside the active element can be represented as the result of propagation of a set of rays that arise inside the pumped region as a result of spontaneous transitions from the upper levels of the active centers [12-14]. Each ASE ray is characterized by its intensity, which increases as the ray propagates inside the pumped region and decreases as it propagates in the unpumped region. Moreover, at each reflection from the beveled side surface of the disk and from its upper surface, the ray intensity can also decrease, since part of the energy can escape from the active element upon reflection. Thus, as a result of multiple passes of the rays inside the active element with a given spatial distribution of $n_{up}$, their intensity grows until it reaches a certain steady-state level. This level is determined by the ratio between the degree of amplification and the degree of attenuation of the rays during their propagation inside the active element. Importantly, the time required to reach the steady-state ASE intensity level is much shorter than the characteristic time of variation of $n_{up}$, since the rays propagate inside the active element with a speed close to the speed of light.

For further consideration, it is convenient to represent the described ASE generation process as a repeating sequence of two stages. The first one consists of the generation of spontaneous radiation and its propagation inside the cylinder of radius $R$, which is equal to the radius of the upper surface of the disk under consideration. The generated rays, propagating inside the active element, reach the boundary of the cylinder of radius $R$. Then, at the second stage, these rays enter the chamfered region of the disk. In this region, each ray undergoes a certain number of reflections from the rear boundary of the active element and from its conical surface until it again finds itself at the boundary of the cylinder of radius $R$. After that, these rays re-enter the cylinder of radius $R$ and propagate in it, repeating the first stage.

Further, when estimating $\left(dn_{up}/dt\right)_{ASE}$, we assume that the generated ASE is monochromatic with a wavelength of $\lambda_s = 1030$ nm. We also assume that the reflection of ASE rays from the lower surface of the disk is specular, the upper surface has an antireflection coating, and the reflection from the conical side surface is described by the Fresnel formulas for the YAG-air interface. In this case we assume that the antireflection coating on the upper surface of the disk is such that the reflection losses for rays incident on the upper and lower surfaces at angles $\alpha$ smaller than $\alpha_{ir}$ (where $\alpha_{ir} = 33.3°$ is the angle of total internal reflection at the YAG-air interface) are greater than the gain per single reflection from the rear surface of the disk. Finally, we estimate the ASE intensity by the intensity of one most unfavorable ray, which propagates inside the cylinder of radius $R$ at an angle of $\alpha$ and is characterized by the largest transmission coefficient per single pass through the cylinder of radius $R$ followed by a pass of the sloped region (see the blue arrows in Fig. 1). Note that in this case the longest propagation path inside the pumped region corresponds to the ray propagating in the plane of the cross-section of the cylinder of radius $R$ (Fig. 1), and the angle $\alpha$ should be greater than or equal to the angle of total internal reflection for the YAG-air interface $\alpha_{ir} = 33.3°$, since rays with $\alpha < \alpha_{ir}$ will be characterized by a lower transmission coefficient due to larger reflection losses at the front surface of the disk. In this case, the ray also enters the sloped region at the same angle $\alpha$ (or $\pi - \alpha$, which is the same in terms of the decrease of the ray intensity after reflection from the sloped region). However, generally, the angle at which the ray leaves the sloped region is different. But since in the general case many rays leave the sloped region at all possible angles, for an analytical estimate of the ASE intensity we again consider the ray propagating at the same most unfavorable angle $\alpha$ in the cross-section of the cylinder along its diameter. In this case, the «initial» intensity of such a ray is taken to be equal to the ray intensity at the previous pass of the active element. This makes it possible to relate the ASE intensity before the $n$-th pass to the ASE intensity after the $(n - 1)$-th pass of the active element, and, as will be seen below, to estimate the range of the parameters of the active element and the pump radiation within which ASE does not lead to parasitic lasing.

Thus, the evolution of the intensity of the considered most unfavorable ASE ray at the $n$-th pass through the active element can be described by two equations

$$
\begin{aligned}
&\frac{dI_{ASE}^{(n)}}{dl} = -N_t C_{Yb} \sigma_{abs,s} I_{ASE}^{(n)}, \\
&\frac{dI_{ASE}^{(n)}}{dl} = N_t C_{Yb} \left[ \left( \sigma_{em,s} + \sigma_{abs,s} \right) n_{up} - \sigma_{abs,s} \right] I_{ASE}^{(n)} + \frac{N_t C_{Yb} n_{up} \hbar \omega_s}{4\pi\tau},
\end{aligned}
\tag{7}
$$

where the first equation describes the attenuation of the ASE intensity in the unpumped regions of the cylinder of radius $R$ (regions (I) and (III) in Fig. 1), while the second equation describes the enhancement of the ASE intensity due to induced transitions (the first term on the right-hand side) and due to spontaneous emission (the second term on the right-hand side). Note that, strictly speaking, the unpumped region of the active element has the shape of a ring with a rectangular cross-section in the vertical plane, and the distinction between regions (I) and (III) is convenient for the mathematical description of the transformation of the intensity of the most unfavorable ray during its propagation in the active element. In (7), $\omega_s = 2\pi c / \lambda_s$ is the frequency of the ASE radiation with a wavelength of $\lambda_s$ = 1030 nm, which coincides with the wavelength of the amplified probe signal, while $\sigma_{em,s}$ and $\sigma_{abs,s}$ are the effective absorption and emission cross sections at the wavelength $\lambda_s$. They are given by the expressions [29, 31]:

$$
\begin{aligned}
&\sigma_{em,s} = \left( -0.007 \cdot T[K] + 4.2 \right) \times 10^{-20} \, [\text{cm}^2], \\
&\sigma_{abs,s} = \sigma_{em,s} \exp\left[ (\hbar \omega_s - E_0) / (k_B T) \right].
\end{aligned}
\tag{8}
$$

Using equations (7), it is easy to show that the ASE intensity when passing through region (I) (Fig. 1) at the $n$-th pass is determined by the expression

$$
I_{ASE,I}^{(n)} = K_{SC} I_{ASE}^{(n-1)} \exp\left( -N_t C_{Yb} \sigma_{abs,s} l_I \right),
\tag{9}
$$

in which $I_{ASE}^{(n-1)}$ is the intensity of the ASE ray after the $(n-1)$-th pass of the active element, and $K_{SC}$ is the transmission coefficient of the ASE ray through the sloped region; when passing through region (II) at the $n$-th pass, the corresponding expression has the form

$$
\begin{aligned}
I_{ASE,II}^{(n)} = {} & I_{ASE,I}^{(n)} \exp\left\{ N_t C_{Yb} \left[ (\sigma_{em,s} + \sigma_{abs,s}) n_{up} - \sigma_{abs,s} \right] l_{II} \right\} + \\
& + \frac{N_t C_{Yb} n_{up} \hbar \omega_s}{4\pi\tau} \cdot \frac{e^{N_t C_{Yb} \left[ (\sigma_{em,s} + \sigma_{abs,s}) n_{up} - \sigma_{abs,s} \right] l_{II}} - 1}{N_t C_{Yb} \left[ (\sigma_{em,s} + \sigma_{abs,s}) n_{up} - \sigma_{abs,s} \right]},
\end{aligned},
\tag{10}
$$

and when passing through region (III), the expression is

$$
I_{ASE,III}^{(n)} = I_{ASE,II}^{(n)} \exp\left( -N_t C_{Yb} \sigma_{abs,s} l_{III} \right).
\tag{11}
$$

In (9)-(11), $l_I$, $l_{II}$, and $l_{III}$ denote the distances that the ASE ray travels inside regions (I), (II), and (III), respectively (Fig. 1). They are given by the expressions:

$$
\begin{aligned}
&l_I = l_{III} = \frac{R(1-\gamma)}{\sin(\alpha)}, \\
&l_{II} = \frac{2\gamma R}{\sin(\alpha)},
\end{aligned}.
\tag{12}
$$

where $\gamma = R_p / R$ is the pump filling factor.

The scheme used in the present work to calculate the transmission coefficient $K_{SC}$ of the ASE through the sloped region is given in the Appendix. For given reflection coefficients at the sloped side surface, the coefficient $K_{SC}$ depends on (a) the slope angle $\beta$, (b) the incidence angle $\alpha$ of the ASE ray at the boundary of the cylinder of radius $R$ (Fig. 1), and (c) the coordinate $z$ of the point of entry of the ASE ray into the sloped region. Below, when estimating the value of $K_{SC}$, we use the average value over the *s*- and *p*-polarizations of the field with unit initial amplitudes, which are defined with respect to the plane of the cross-section of the disk (it is shown in Fig. 1). Note that, as shown in the Appendix, for the most unfavorable ASE ray propagating at an angle of $\alpha$ and characterized by the largest transmission coefficient per pass including the passage of the sloped region of the disk, the coefficient $K_{SC}$ is practically independent of the coordinate $z_i$ of the point of entry into the sloped region (see Fig. A1). As a result, below we neglect the dependence of $K_{SC}$ on the coordinate $z_i$, i.e., we will assume that $K_{SC} = K_{SC}(\alpha, \beta)$.

Thus, combining (9)-(11), one can relate the ASE intensity at the *n*-th pass, $I_{ASE}^{(n)}$, to the ASE intensity at the $(n-1)$-th pass, $I_{ASE}^{(n-1)}$:

$$I_{ASE}^{(n)} = G_{ASE} K_{SC}(\alpha, \beta) I_{ASE}^{(n-1)} + I_{SE}, \tag{13}$$

where

$$G_{ASE} = e^{-2 N_t C_{Yb} \sigma_{abs,s} l_I} \cdot e^{N_t C_{Yb} \left[ (\sigma_{em,s} + \sigma_{abs,s}) n_{up} - \sigma_{abs,s} \right] l_{II}} \tag{14}$$

is the transmission coefficient of the ASE ray inside the cylinder of radius $R$ of the active element, while

$$I_{SE} = \frac{N_t C_{Yb} n_{up} \hbar \omega_s}{4 \pi \tau} e^{-N_t C_{Yb} \sigma_{abs,s} l_I} \cdot \frac{e^{N_t C_{Yb} \left[ (\sigma_{em,s} + \sigma_{abs,s}) n_{up} - \sigma_{abs,s} \right] l_{II}} - 1}{N_t C_{Yb} \left[ (\sigma_{em,s} + \sigma_{abs,s}) n_{up} - \sigma_{abs,s} \right]} \tag{15}$$

is the intensity of the spontaneous radiation generated during a single pass through the active element. Successively applying the recurrence relation (13), one can show that $I_{ASE}^{(n)}$ is determined by a geometric series:

$$I_{ASE}^{(n)} = I_{SE} \sum_{k=0}^{n-1} \left( G_{ASE} K_{SC}(\alpha, \beta) \right)^k, \tag{16}$$

which converges for $n \to \infty$ provided that

$$G_{ASE} K_{SC}(\alpha, \beta) < 1, \tag{17}$$

that is, when the degree of ASE amplification at a given upper-level population $n_{up}$ upon a single pass of the active element is less than the magnitude of the attenuation of its intensity upon passage through the unpumped (absorbing) regions and the sloped region. Otherwise, ASE will lead to parasitic lasing, which will decrease $n_{up}$ until inequality (17) is satisfied again. In this regard, below, for brevity, we will call condition (17) the condition of the absence of parasitic lasing.

It is worth noting that the product $G_{ASE} K_{SC}(\alpha, \beta)$ has also the meaning of the transmission coefficient of an ASE ray propagating inside the cylinder of radius $R$ at an arbitrary angle $\alpha$. Since expressions (16) and (17) are derived for the most unfavorable ASE ray, they assume that the corresponding angle $\alpha$ is chosen from the condition of maximization of the product $G_{ASE} K_{SC}(\alpha, \beta)$ for a fixed geometry of the active element and pump parameters. In this regard, the proposed approach to estimating the ASE intensity and, in particular, condition (17) make it possible to obtain a «lower limit» of the range of values of the parameters of the active element and pump radiation, within which ASE does not lead to parasitic lasing.

Thus, the intensity of the generated ASE is given by the expression

$$I_{ASE} = \lim_{n \to \infty} (I_{ASE}^{(n)}) = \frac{I_{SE}}{1 - G_{ASE} K_{SC}(\alpha, \beta)}, \tag{18}$$

and its contribution $\left( dn_{up}/dt \right)_{ASE}$ to the rate equation (6) for the upper-level population of $Yb^{3+}$ ions has the form

$$\begin{aligned} \left( \frac{dn_{up}}{dt} \right)_{ASE} &= \frac{I_{ASE}}{\hbar \omega_s} \cdot \left[ (\sigma_{em,s} + \sigma_{abs,s}) n_{up} - \sigma_{abs,s} \right] = \\ &= \frac{n_{up}}{4 \pi \tau} \cdot \frac{\left( K_{p,0}^{(h)} \right)^{\frac{\sigma_{abs,s}}{\sigma_{abs,p}} (1-\gamma) \frac{R/h}{\sin(\alpha)}} \cdot [G_s^{\frac{\gamma R/h}{\sin(\alpha)}} - 1]}{1 - K_{SC}(\alpha, \beta) \left( K_{p,0}^{(h)} \right)^{\frac{2 \sigma_{abs,s}}{\sigma_{abs,p}} (1-\gamma) \frac{R/h}{\sin(\alpha)}} G_s^{\frac{\gamma R/h}{\sin(\alpha)}}}, \end{aligned} \tag{19}$$

where, for further convenience, the following notations are introduced

$$\begin{aligned} G_s &= \exp\left\{2N_t C_{Yb}\left[(\sigma_{em,s}+\sigma_{abs,s})n_{up}-\sigma_{abs,s}\right]h\right\}, \\ K_{p,0}^{(h)} &= \exp\left(-N_t C_{Yb}\sigma_{abs,p}h\right), \end{aligned} \tag{20}$$

which are the gain coefficient of the probe amplified radiation at $\lambda_s = 1030$ nm upon a double pass through the thin-disk active element as a result of a single reflection from the mirror at the rear surface of the disk, and the unperturbed transmission coefficient of the pump radiation upon a single (forward) pass through the active element, respectively.

Thus, substituting (3), (5), and (19) into the rate equation (6), we obtain the following equation, which describes the time dynamics of the upper-level population $n_{up}$:

$$\frac{dn_{up}}{dt} = \frac{P_p}{I_p^{(sat)}\tau\pi R^2\gamma^2}\cdot\frac{\sqrt{K_p^{(h)}}\cdot\left(1-K_p^{(h)2M_p}\right)}{1-K_p^{(h)}}\cdot\frac{\ln(K_p^{(h)})}{\ln(K_{p,0}^{(h)})}-\frac{n_{up}}{\tau_{eff}}, \tag{21}$$

where $I_p^{(sat)} = \hbar\omega_p/(\sigma_{abs,p}\tau)$ is the saturation intensity of the pump radiation, while $\tau_{eff}$ is the effective decay time, which is shorter than the spontaneous relaxation time $\tau$ due to ASE and nonlinearly depends on $n_{up}$ [15-18]. In the case under consideration it is given by

$$\frac{1}{\tau_{eff}} = \frac{1}{\tau}\left\{1+\frac{1}{4\pi}\cdot\frac{\left(K_{p,0}^{(h)}\right)^{\frac{\sigma_{abs,s}}{\sigma_{abs,p}}(1-\gamma)\frac{R/h}{\sin(\alpha)}}\cdot[G_s^{\frac{\gamma R/h}{\sin(\alpha)}}-1]}{1-K_{SC}(\alpha,\beta)\left(K_{p,0}^{(h)}\right)^{\frac{2\sigma_{abs,s}}{\sigma_{abs,p}}(1-\gamma)\frac{R/h}{\sin(\alpha)}}G_s^{\frac{\gamma R/h}{\sin(\alpha)}}}\right\}. \tag{22}$$

Equation (21) can also be rewritten in terms of the gain coefficient $G_s$ (see (20)), which can be measured in the experiment:

$$\begin{aligned} \frac{dG_s}{dt} = {} & \frac{2\sigma_{abs,s}}{\sigma_{abs,p}}\cdot\frac{P_p}{n_{up}^{(th)}I_p^{(sat)}\tau\pi R^2\gamma^2}\cdot G_s\cdot\frac{\sqrt{K_p^{(h)}}\cdot\left(1-K_p^{(h)2M_p}\right)\ln(1/K_p^{(h)})}{1-K_p^{(h)}}- \\ & -\frac{G_s}{\tau_{eff}}\left[\frac{2\sigma_{abs,s}}{\sigma_{abs,p}}\ln(1/K_{p,0}^{(h)})+\ln(G_s)\right], \end{aligned} \tag{23}$$

where the pump transmission coefficient per single pass through the active element (3) is related to the gain coefficient $G_s$ by the following relation:

$$K_p^{(h)} = \left(K_{p,0}^{(h)}\right)^{1-n_{up}^{(th)}/n_{up}^{(sat)}}\cdot G_s^{\frac{n_{up}^{(th)}}{n_{up}^{(sat)}}\cdot\frac{\sigma_{abs,p}}{2\sigma_{abs,s}}}, \tag{24}$$

and $n_{up}^{(sat)} = \sigma_{abs,p}/(\sigma_{abs,p}+\sigma_{em,p})$ is the upper-level population at which the active medium becomes transparent to the pump radiation, $n_{up}^{(th)} = \sigma_{abs,s}/(\sigma_{abs,s}+\sigma_{em,s})$ is the threshold value of the population for the amplified signal, above which $G_s > 1$.

## 3. Analysis of the condition for the absence of parasitic lasing

Furthermore, the condition for the absence of parasitic lasing (17), obtained in the previous section, under which Eqs. (21) and (23) are valid, imposes constraints on the geometric dimensions of the active element, as well as on the characteristics of the pump radiation. Let us rewrite condition (17) in the following form:

$$K_{SC}(\alpha,\beta)\cdot G_s^{\frac{\gamma R/h}{\sin(\alpha)}}\cdot\left(K_{p,0}^{(h)}\right)^{\frac{2\sigma_{abs,s}}{\sigma_{abs,p}}(1-\gamma)\frac{R/h}{\sin(\alpha)}} < 1. \tag{25}$$

It can be seen that the first factor on the left-hand side of the inequality characterizes the degree of ASE attenuation due to the presence of the sloped region of the disk, the second factor characterizes the ASE amplification in the pumped region, whereas the last factor describes the ASE attenuation in the unpumped regions of the disk. At the same time, (25) relates the geometric dimensions of the thin-disk active element, such as the aspect ratio $R/h$, the product of the doping degree and the disk thickness $C_{Yb}h$ (i.e., the unperturbed pump absorption coefficient $K_{p,0}^{(h)}$) and the slope angle $\beta$, to the gain $G_s$ achieved as a result of pumping characterized by the pump filling factor $\gamma$, as well as the propagation angle $\alpha$ of the most unfavorable ASE ray, by which its intensity is estimated. Taking the natural logarithm of both sides of inequality (25), the condition for the absence of parasitic lasing can be rewritten as:

$$\frac{R}{h} \cdot \left[ \gamma \ln(G_s) + \frac{2\sigma_{abs,s}}{\sigma_{abs,p}} (1-\gamma) \ln(K_{p,0}^{(h)}) \right] < \Phi(\alpha, \beta), \tag{26}$$

where

$$\Phi(\alpha, \beta) = \sin(\alpha) \cdot \ln\left(1/K_{SC}(\alpha, \beta)\right). \tag{27}$$

In contrast to form (25), in inequality (26) the left-hand side does not depend on the angles $\alpha$ and $\beta$, i.e., on the presence or absence of the sloped region of the thin-disk active element, whereas the right-hand side is determined solely by the geometry of the sloped region as well as by the trajectory of the considered ASE ray. Thus, the quantity $\Phi(\alpha, \beta)$ makes it possible to determine the trajectory of the most unfavorable ASE ray, i.e., the angle $\alpha$, which, for a given geometry of the active element, is characterized by the highest transmission coefficient per single pass. For a given slope angle $\beta$, this trajectory corresponds to the angle $\alpha \geq \alpha_{ir}$, at which the minimum value of $\Phi(\alpha, \beta)$ is achieved.

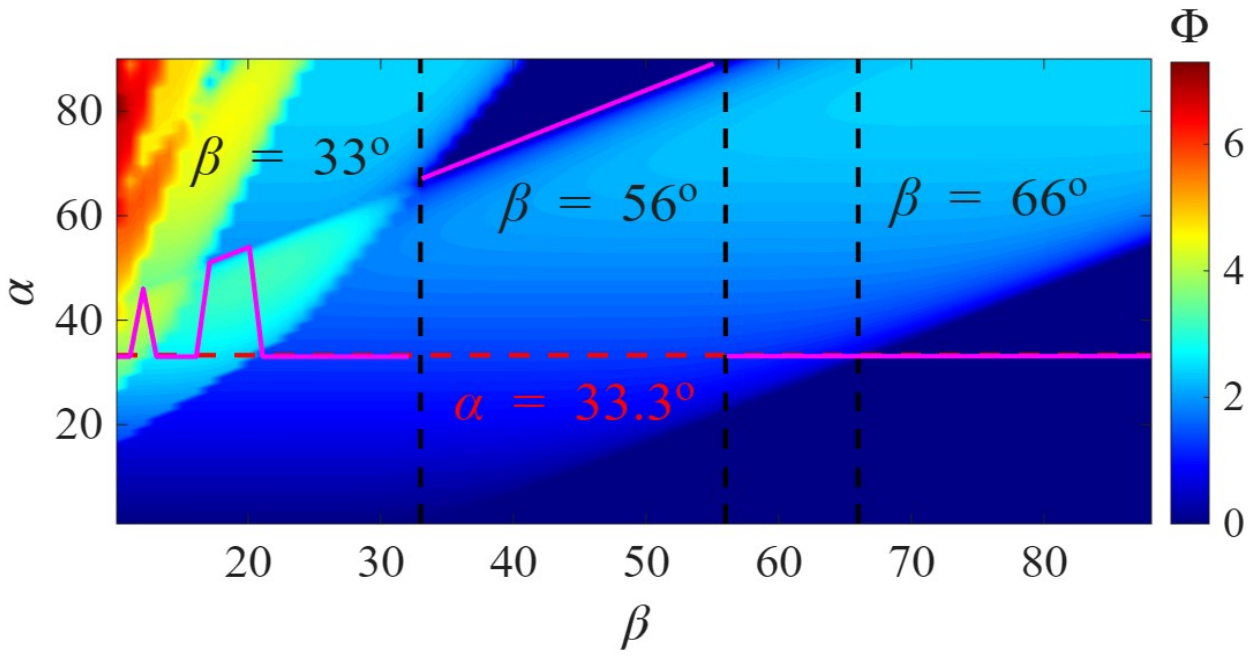

Fig. 2. Dependence of the quantity $\Phi$ (27) on the slope angle $\beta$ and the propagation angle $\alpha$ of the ASE ray. The red horizontal dashed line corresponds to the angle of total internal reflection at the YAG-air interface, $\alpha_{ir} = 33.3°$; the black vertical dashed lines correspond to the boundaries of the ranges of the angle $\beta$ within which the condition for the absence of ASE-induced parasitic lasing can be satisfied for any pump filling factor $\gamma$. The purple solid line corresponds to the angles $\alpha$ as function of the angle $\beta$, which correspond to the most unfavorable ASE ray.

Figure 2 shows the dependence of $\Phi(\alpha, \beta)$. It can be seen that for $\alpha \geq \alpha_{ir} = 33.3°$ there are two ranges of the angle $\beta$, $33° < \beta < 56°$ and $\beta > 66°$, in which the minimum value of $\Phi$ is $\Phi = 0$. In this case, the sloped region of the thin-disk active element acts as an ideal mirror for the rays corresponding to $\Phi = 0$. Among them, the most unfavorable ray is characterized by the minimum angle $\alpha \geq \alpha_{ir}$, since, according to (12), such a ray has the longest propagation path inside the pumped region of the active element. Thus, for $\beta > 66°$ it is $\alpha = \alpha_{ir} = 33.3°$, whereas for $33° < \beta < 56°$ the propagation angle of the most unfavorable ASE ray depends linearly on the slope angle $\beta$: $\alpha \approx \beta + 34°$ (see the purple solid line in Fig. 2). Consequently, since for $33° < \beta < 56°$ and $\beta > 66°$ the sloped side surface of the active element in fact does not attenuate ASE, the condition for the absence of parasitic lasing can be satisfied for $G_s > 1$ only due to the presence of the unpumped region of the active element, i.e., only for $\gamma < 1$. Otherwise, when the entire useful volume of the active element is filled with the pump radiation, i.e., for $\gamma = 1$, ASE will not allow the thin-disk active element to be used as an amplifier.

At the same time, for $56° < \beta < 66°$ and $\beta < 33°$, the quantity $\Phi > 0$ for the considered ASE rays with $\alpha \geq \alpha_{ir} = 33.3°$. In this case, the sloped region of the active element attenuates ASE. Moreover, the greater the number of reflections from the sloped surface, the smaller $K_{SC}$ and, consequently, the higher $\Phi$. It can also be seen from Fig. 2 that in the range $56° < \beta < 66°$ the minimum value of $\Phi$ is achieved for $\alpha = \alpha_{ir} = 33.3°$ (see the purple solid line), i.e., for the ray propagating inside the active element at the angle of total internal reflection. In turn, for $\beta < 33°$, there are specific ranges of the angles $\alpha$ and $\beta$ at the boundaries of which $\Phi$ exhibits a discontinuity caused by an increase in the number of reflections from the sloped surface of the disk by one. At the same time (see the purple solid line), for almost all $\beta < 33°$ the most unfavorable ray is the ASE ray with $\alpha = \alpha_{ir}$. However, there are also angles $\beta$ for which the most unfavorable ray corresponds to $\alpha > \alpha_{ir}$. In particular, this occurs for $17^{o} \le \beta \le 20^{o}$. Thus, the thin-disk active element can be used as an amplifier for any pump filling factor $\gamma$ only for the sloped angles $56° < \beta < 66°$ and $\beta < 33°$.

Finally, from the condition of the absence of parasitic lasing (25), for a given geometry of the pump and the active element, one can also obtain an estimate of the maximum achievable gain coefficient $G_s^{(\text{max})}$. Indeed, inequality (25) can be rewritten as:

$$G_s < G_s^{(\text{max})}, \tag{28}$$

where

$$G_s^{(\text{max})} = \left(1/K_{SC}\right)^{\frac{\sin(\alpha)}{\gamma R/h}} \cdot \left(1/K_{p,0}^{(h)}\right)^{\frac{2\sigma_{abs,s}}{\sigma_{abs,p}} \cdot \frac{1-\gamma}{\gamma}}, \tag{29}$$

and the angle $\alpha$ depends on the angle $\beta$ (the purple solid line in Fig. 2). It is important to note that $G_s^{(\text{max})}$ determines only the upper limit on the gain $G_s$ associated with ASE. It can be seen from (29) that the maximum achievable gain $G_s^{(\text{max})}$ is determined by the product of two factors. The first one is determined by the degree of ASE attenuation in the sloped region, whereas the second one — by the degree of ASE attenuation in the unpumped regions of the active element. In particular, if the sloped angle of the thin-disk active element falls within the ranges $33° < \beta < 56°$ and $\beta > 66°$, where there are ASE rays for which the sloped surface of the active element is mirror-like, then

$$G_s^{(\text{max})} = \left(1/K_{p,0}^{(h)}\right)^{\frac{2\sigma_{abs,s}}{\sigma_{abs,p}} \cdot \frac{1-\gamma}{\gamma}} \approx \exp\left(2N_t\sigma_{abs,s}C_{Yb}Rh/R_p\right), \tag{30}$$

where the last approximate equality is written for the case $\gamma << 1$. Thus, in this case, the smaller the volume of the active element occupied by the pump radiation, the higher the gain that can potentially be achieved.

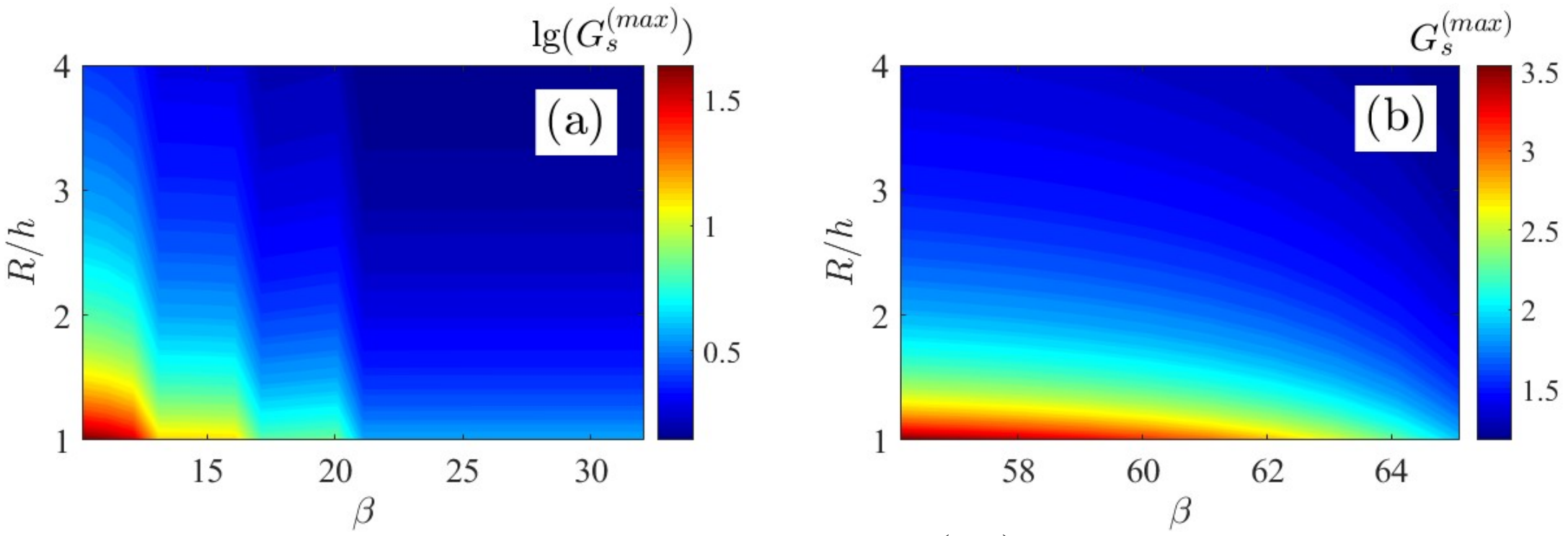

Fig. 3. Dependence of the maximum achievable gain $G_s^{(\text{max})}$ on the slope angle $\beta$ and the aspect ratio $R/h$ for $\gamma = 1$, the angles (a) $\beta < 33°$ and (b) $56° < \beta < 66°$, and the corresponding angles $\alpha$ (see the purple solid line in Fig. 2) according to (32).

At the same time, for an active element with $56° < \beta < 66°$ and $\beta < 33°$, the maximum achievable gain $G_s^{(\text{max})}$ turns out to be larger than (30) due to the ASE losses in the sloped region. Moreover, from the point of view of pumping the active element, an important limiting case is $\gamma = 1$, when the pump radiation fills the entire volume of the cylinder of radius $R$ of the active element. Indeed, the pumping efficiency of the active element can be characterized by the amount of energy stored in it, which can subsequently be extracted during the process of amplification of radiation with a wavelength of 1030 nm. Under the considered conditions, this energy is determined by the expression

$$E_{st} = \hbar\omega_s N_t C_{Yb} \pi R_p^2 \cdot \left( n_{up} - n_{up}^{(th)} \right) = S_{st} \pi R_p^2, \tag{31}$$

where $S_{st} = \left( \hbar\omega_s n_{up}^{(th)} / 2\sigma_{abs,s} \right) \ln(G_s)$ is the density of stored energy, which depends only on the gain $G_s$. Thus, to achieve the largest stored energy, the pump radiation should occupy the maximum possible volume of the active element, which corresponds to the pump filling factor $\gamma = 1$. In this case, according to (29), the maximum achievable value of the gain is determined by the expression

$$G_s^{(\max)} = \left( 1/K_{SC} \right)^{\frac{\sin(\alpha)}{R/h}}, \tag{32}$$

i.e., it is determined solely by the geometry of the active element — its aspect ratio $R/h$ and the beveling angle $\beta$ (in this case, the angle $\alpha$ is determined by the angle $\beta$, see the purple solid line in Fig. 2 in the ranges $56° < \beta < 66°$ and $\beta < 33°$). The dependence (32) is shown in Fig. 3. It is interesting to note that, for small angles $\beta$ in the range $\beta < 33°$, due to several reflections from the conical surface of the active element, $G_s^{(\max)}$ can be large. For example, for $R/h = 1$ and $\beta = 10°$, $G_s^{(\max)} \approx 45$, whereas for $\beta = 30°$ and the same $R/h$, $G_s^{(\max)} \approx 3.8$. At the same time, with increasing aspect ratio $R/h$, the quantity $G_s^{(\max)}$ decreases rapidly due to the increase in the ASE intensity.

## 4. Comparison with experiment

To verify the proposed theoretical model, a series of experiments was carried out to measure the dependence of the gain coefficient $G_s$ on the pump pulse duration $\Delta t_p$ for three thin-disk active elements, which will hereafter be denoted, for brevity, as AE1, AE2, and AE3. Table 1 presents their main characteristics, as well as the characteristics of the radiation used to pump each active element. Note that all three considered active elements have bevel angles $\beta$ falling into the range $\beta < 33°$, where the sloped side surface leads to ASE suppression. In particular, for AE1 $\beta \approx 31°$, while for AE2 and AE3 $\beta \approx 26.6°$. According to Fig. 2, in this case the most unfavorable ASE ray is the ray propagating at an angle $\alpha = \alpha_{ir}$. Moreover, the sloped region attenuates ASE identically for all the active elements, since in all cases the quantity $\Phi$ is the same and equals $\Phi \approx 1.35$. At the same time, the aspect ratios of AE1 and AE2 are close to each other (for AE1 $R/h = 3.33$, while for AE2 $R/h = 3$), whereas the pump filling factor of AE1 is larger than that of AE2 (for AE1 $\gamma = 0.6$, while for AE2 $\gamma = 0.4$); for AE3 $R/h = 6$, and $\gamma \approx 0.73$. In addition, for AE1 the unperturbed pump absorption coefficient per single forward pass is $K_{p,0}^{(h)} \approx 0.71$, for AE2 – $K_{p,0}^{(h)} \approx 0.43$, and for AE3 – $K_{p,0}^{(h)} \approx 0.58$. As a result, since $K_p^{(h)} > K_{p,0}^{(h)}$, according to inequality (4) and the chosen critical value $\delta_{crit} = 0.1$, AE1 is the most uniformly pumped active element, whereas in AE2 and AE3 the nonuniformity of the pump radiation over the volume of the pumped region exceeds 10%. Note also that in the experiments with the active elements AE1 and AE2, a pump source with a maximum power reaching $P_p^{(\max)} = 2.5$ kW was used, whereas in experiments with AE3, another source was used, whose maximum power is $P_p^{(\max)} = 90$ kW. Thus, the set of active elements used in the experiments makes it possible to directly observe the effect of the pump filling factor $\gamma$, the aspect ratio $R/h$ and the degree of pumping uniformity on the magnitude of the achievable gain coefficient $G_s$ and to compare these results with those predicted by the theoretical model (23).

Table 1: parameters of the active elements and of the pump radiation used in the experiments

| Active element | $C_{Yb}$ | $h$ (mm) | $R$ (mm) | $R_{ext}$ (mm) | $P_p$ (kW) | $R_p$ (mm) | $M_p$ | $\nu_p$ (Hz) | $T_{term}$ (K) |
| --- | --- | --- | --- | --- | --- | --- | --- | --- | --- |
| AE1 | 2 | 1.5 | 5 | 7.5 | 2.5 | 3 | 20 | 92 | 288 |
| AE2 | 3 | 2.5 | 7.5 | 12.5 | 2.5 | 3 | 20 | 92 | 288 |
| AE3 | 2 | 2.5 | 15 | 20 | 90 | 10.9 | 4 | 10 | 298 |

Fig. 4 shows the general scheme of the experiment on pumping a thin-disk active element with sloped side surface, mounted on a thermostat, and measuring the gain coefficient $G_s$. To measure $G_s$, a narrowband laser at a wavelength of 1030 nm was used. The collimated radiation from this laser was directed at an incidence angle close to 0° into the active element, in which, as a result of the action of a pump pulse with peak power $P_p$ and duration $\Delta t_p$, the gain coefficient $G_s$ is achieved at the end of the pump pulse. Note that in the experiment, for each active element, we fixed the pump pulse power $P_p$ at the level $P_p^{(\text{max})}$ and varied its duration $\Delta t_p$ to minimize the effect of ASE on the stored energy. After that, the amplified laser beam leaving the active element fell onto a flat dielectric mirror, which directed it to the photodiode. As a result, for a given $\Delta t_p$, the oscillogram of the amplified laser radiation $S(t)$, averaged over the time window $\Delta t_{av}$ (which was taken equal to $\Delta t_{av} = 0.012$ ms), was recorded, and the gain coefficient $G_s$ was calculated from the change in the level of the registered signal of the continuous laser radiation at 1030 nm under the action of a sequence of pump radiation pulses. The characteristic shape of the registered oscillogram is shown in Fig. 5 by the red line. The quantity $G_s$ was calculated as follows:

$$G_s = G_s^{(0)} S_{\text{max}} / S_0 , \tag{33}$$

where $G_s^{(0)} = G_s \big|_{n_{up}=0}$ is the absorption coefficient of the radiation at 1030 nm, or, in other words, the gain coefficient in the absence of pump radiation, $S_{\text{max}} = \max(S(t))$, and $S_0$ is the level of the signal $S(t)$ in the time region where the pump pulse is absent (Fig. 5).

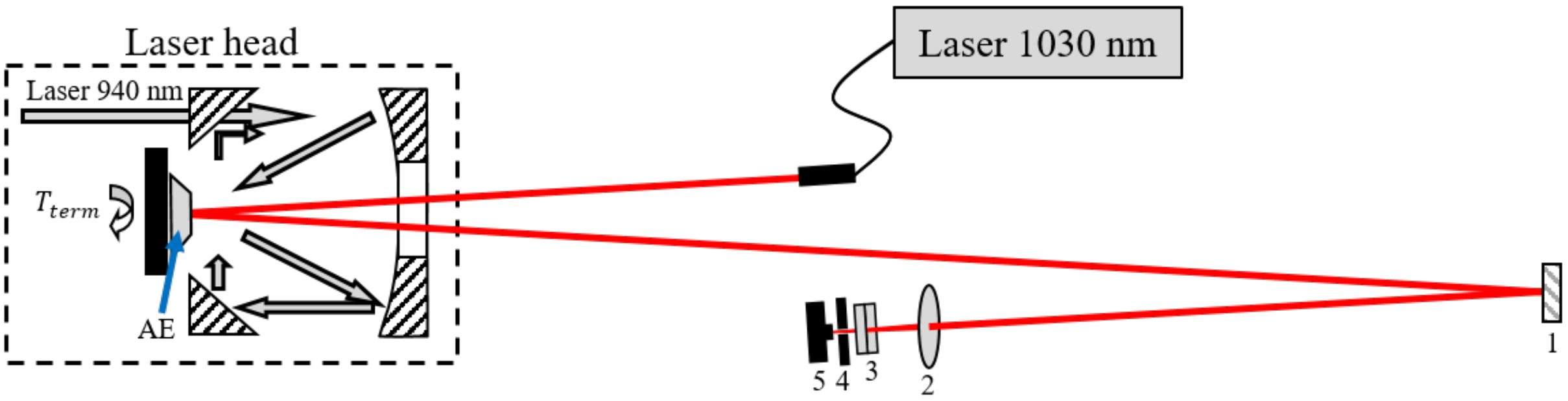

Fig. 4. General scheme of the experimental setup for measuring the gain coefficient. 1 – flat mirror, 2 – focusing lens, 3 – 940 nm radiation filter, 4 – pinhole, 5 – photodiode. The gray arrows schematically show the propagation path of the pump radiation with a wavelength of 940 nm; the red line shows the propagation path of the continuous laser radiation with a wavelength of 1030 nm, which was used to measure the gain coefficient.

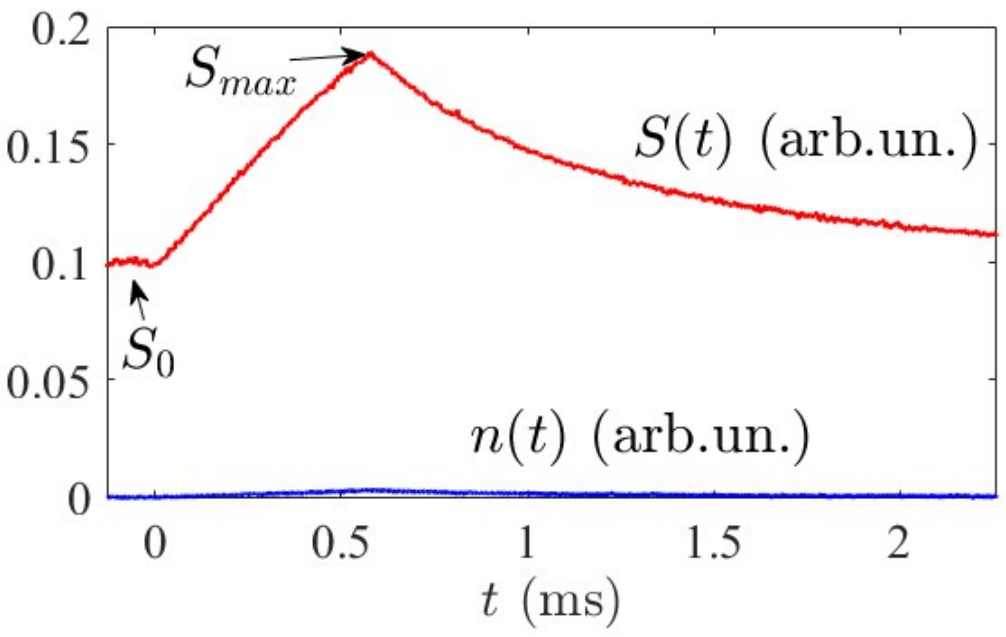

Fig. 5. Temporal dependence of the signal $S(t)$ (red line), registered at the photodiode with the noise component $n(t)$ (blue line) subtracted, at $\Delta t_p = 0.55$ ms for active element AE1.

Note that this method of measuring the gain coefficient has two drawbacks. First, since the laser radiation at 1030 nm in the considered scheme is weak and the gain in the thin-disk active element per single reflection from the lower surface is comparatively small, a significant error arises in the signal measured at the photodiode, because the latter can also register ASE, whose intensity can be comparable with that of the amplified laser radiation. Second, the pump radiation at the wavelength of 940 nm can fall onto the photodiode and, due to its large initial power, introduce a substantial error into the measured signal. As a result, the photodiode registers a signal $S_n(t)$, which contains a noise component $n(t)$ originating from ASE and the pump radiation, which should be subtracted from $S_n(t)$ when calculating the gain coefficient $G_s$ achieved by the end of the pump pulse, i.e.

$$S(t) = S_n(t) - n(t), \tag{34}$$

where the noise component of the registered signal $n(t)$ was measured in the absence of laser radiation at 1030 nm.

To minimize the noise component of the registered signal $n(t)$, the optical path between the active element and the photodiode was increased to several meters, and a pinhole (element 4 in Fig. 4) was placed in front of the photodiode. As a result, since ASE has a much larger divergence than the collimated laser radiation, the ASE reaching the photodiode is substantially reduced. In addition, in order to reduce the registered pump radiation, an additional flat mirror was used (element 1 in Fig. 4), owing to which the pump radiation does not fall directly onto the photodiode. Also, an additional dichroic mirror was placed in front of the photodiode (element 3 in Fig. 4), which transmits radiation at the wavelength of 1030 nm and reflects the pump radiation at the wavelength of 940 nm. As can be seen from Fig. 5 (blue line), this made it possible to almost completely suppress the noise component of the signal $n(t)$ registered at the photodiode in the absence of laser radiation at 1030 nm.

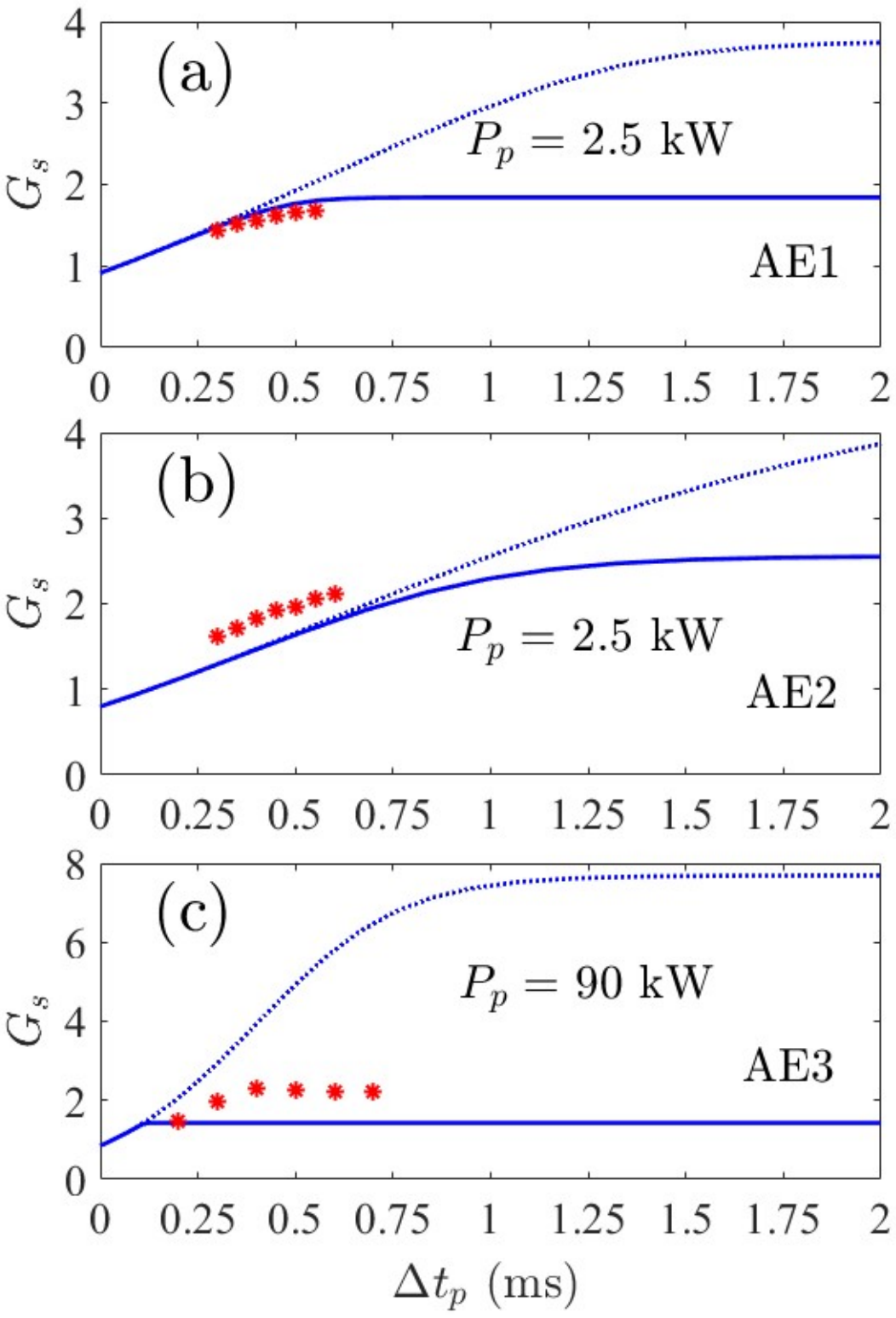

Fig. 6. Gain coefficient $G_s$ as a function of the pump pulse duration $\Delta t_p$ for the active elements (a) AE1, (b) AE2 and (c) AE3, whose geometric dimensions and pump parameters are given in Table 1. Red stars correspond to the experimental values obtained according to (33); the blue solid line corresponds to the dependences obtained by numerically integrating equation (23); the blue dashed line corresponds to the dependences obtained by numerically integrating equation (23) without taking ASE into account.

In Fig. 6, red stars show the experimentally obtained values of the gain coefficient $G_s$ for different values of the pump pulse duration $\Delta t_p$ for the three considered active elements. For comparison, this figure also shows the dependences $G_s(\Delta t_p)$ obtained by integrating equation (23) over the interval from 0 to $\Delta t_p$ with the initial condition $G_s\big|_{t=0} = G_s^{(0)}$. The blue solid lines in Fig. 6 correspond to the case when ASE is taken into account, i.e., when in (23) $\tau_{eff}$ is given by (22), whereas the blue dashed lines correspond to the case when ASE in (23) is not taken into account, i.e., when $\tau_{eff} = \tau$. It is important to note that, although equation (23) allows one to take into account the heating of the active element by substituting the corresponding temperature $T$, the theoretical curves in Fig. 6 are plotted under the assumption that the temperature of the active element is constant and equals the thermostat temperature, $T = T_{term}$. Due to this, to obtain the dependences $G_s(\Delta t_p)$ on the basis of equation (23), it is sufficient to integrate (23) once over the time interval from 0 to the maximum considered value of $\Delta t_p$. In the experiment, the maximum value of $\Delta t_p$ is determined by the threshold temperature above which the active element deforms or is destroyed. At the same time, when calculating the theoretical dependences, as the maximum value we chose $\max(\Delta t_p) = 2$ ms, which makes it possible to explicitly compare the cases of taking and not taking ASE into account. Note that, within the experimental values of $\Delta t_p$, the heating of the active element leads to a slight decrease in $G_s$, which can be neglected on the scale of Fig. 6.

Fig. 6(a) corresponds to the active element AE1. It can be seen that in this case the theoretical dependence $G_s(\Delta t_p)$ with ASE taken into account agrees qualitatively and quantitatively with the experimental values of $G_s$. In the range 0.3 ms $\leq \Delta t_p \leq$ 0.45 ms, an almost linear increase in $G_s$ is observed, whereas at $\Delta t_p \geq 0.45$ ms the dependence reaches a steady-state value, which according to the theory is approximately $G_s \approx 1.8$, while in the experiment at $\Delta t_p = 0.55$ ms $G_s \approx 1.7$. This small difference is caused by the heating of the active element during pumping, which was not taken into account when solving equation (23). It is important to note that the achieved limiting value of $G_s$ for AE1 and the pump radiation parameters (see Table 1) turns out to be close to the maximum achievable value of the gain coefficient $G_s^{(\max)}$ (29), which in this case is approximately $G_s^{(\max)} \approx 2$. At the same time, if there were no ASE (blue dashed line), the steady-state value of $G_s$ would be approximately 3.7 and is reached for the pump duration $\Delta t_p \geq 1.7$ ms.

Fig. 6(b) corresponds to the active element AE2. It can be seen that, unlike AE1, in this case qualitative agreement is observed between the theoretical dependence $G_s(\Delta t_p)$ and the experimental one: over the entire considered interval 0.3 ms $\leq \Delta t_p \leq$ 0.6 ms, an almost linear increase in $G_s$ is observed since ASE turns out to be weaker than in the case of AE1 due to the smaller pump filling factor $\gamma$. At the same time, the experimental values of $G_s$ slightly exceed the theoretical ones, which can be explained by a relatively strong nonuniformity of the pump radiation along the $z$ axis of the active element. Indeed, the theoretical estimate of the quantity $K_p^{(h)}$ (3) in this case varies within the limits from 0.43 to 0.55 as $\Delta t_p$ changes from 0 to 2 ms. Comparing these values of $K_p^{(h)}$ with the minimum value obtained at $\delta_{crit} = 0.1$ (see inequality (4)), one can conclude that in the considered case of element AE2 the degree of nonuniformity of the pump radiation inside the active element exceeds 10%. As a result, the population inversion at the rear boundary of the active element turns out to be smaller, which, combined with the longer ASE propagation path compared with the distance traveled by the amplified radiation inside the active element, leads to a lower ASE intensity and, as a consequence, to a higher resulting gain coefficient of the radiation at 1030 nm. Furthermore, from a comparison of Fig. 6(a) and Fig. 6(b) it can be seen that, thanks to the additional ASE losses in the case of element AE2 due to the smaller $\gamma$, the theoretical estimate of the steady-state value $G_s \approx 2.5$ turns out to be higher than in the case of element AE1 despite the fact that the pump radiation parameters, such as the power $P_p$, the duration $\Delta t_p$, and the beam radius $R_p$, are identical in both cases (see Table 1). At the same time, due to the corresponding increase in the time $\tau_{eff}$ with respect to the case of element AE1, the steady-state value of $G_s$ is attained at $\Delta t_p \geq 1.3$ ms. Note also that in the case of Fig. 6(b), owing to the increased ASE losses in the unpumped regions of the active element, the steady-state value $G_s \approx 2.5$ turns out to be substantially smaller than the maximum achievable value $G_s^{(\text{max})}$, which in this case is $G_s^{(\text{max})} \approx 4.3$. This means that, by increasing, for example, in the power of the pump radiation $P_p$, larger steady-state values of $G_s$ can be obtained with the same geometry of the active element.

Finally, Fig. 6(c) corresponds to the element AE3. Here, as in the case of AE2, qualitative agreement is observed between the theoretical and experimental dependences $G_s(\Delta t_p)$. At the same time, the experimental values slightly exceed the theoretical ones, which is caused by the nonuniform distribution of the pump radiation inside the active element: in this case the theoretical estimate gives $0.58 \leq K_p^{(h)} \leq 0.65$, i.e., the degree of nonuniformity of the pump radiation turns out to be greater than or equal to 10%. In particular, the steady-state value of the gain coefficient in the experiment is approximately $G_s \approx 2.2$, whereas in theory it is $G_s \approx 1.4$ and close to the theoretical estimate of the maximum possible value $G_s^{(\text{max})} \approx 1.44$. At the same time, owing to the largest pump filling factor $\gamma$ among the considered elements, in AE3 ASE leads to the strongest decrease in the steady-state gain coefficient $G_s$ – from approximately 7.7 in the case if the absence of ASE to approximately 1.4.

Thus, the proposed model for describing the pumping of a thin-disk active element with sloped side surface agrees qualitatively with the experimental data. Moreover, if the nonuniformity of the pump radiation inside the active element is smaller than 10%, the dependences obtained theoretically are quantitatively close to the experimental ones.

## 5. Conclusion

Thus, in this work, a theoretical model has been proposed for describing the pumping of a thin-disk $Yb^{3+}$:YAG active element with a sloped side surface, taking into account the generation of amplified spontaneous emission (ASE). Within this model, the ASE intensity is estimated from the intensity of one most unfavorable ray, which is characterized by the highest transmission coefficient through the active element with allowance for reflection from the slope surface, where, due to Fresnel losses, its intensity can be additionally reduced.

One of the important consequences of the proposed model is the condition for the absence of parasitic lasing, according to which the increase in the intensity of the most unfavorable ASE ray upon its passage through the pumped region of the active element should not exceed the losses caused by its passage through the unpumped regions of the active element and its sloped region. This condition relates the geometric dimensions of the thin-disk active element, such as the aspect ratio $R/h$, the product of the doping degree and the disk thickness $C_{Yb}h$, and the bevel angle $\beta$, with the value of the gain coefficient at the wavelength of 1030 nm, $G_s$, achieved as a result of pumping with the pump filling factor $\gamma = R_p/R$ ($R_p$ is the pump spot radius), as well as with the propagation angle of the most unfavorable ASE ray $\alpha$, by which its intensity is evaluated. It is shown that for angles $\beta > 66°$ and $33° < \beta < 56°$, the sloped region of the active element does not attenuate ASE, since the conditions of specular reflection from the sloped surface are satisfied for the most unfavorable ASE ray. In this case, the condition for the absence of parasitic lasing can be fulfilled for $G_s > 1$ only due to the presence of the unpumped region of the active element, i.e., only at $\gamma < 1$. Otherwise, when the entire useful volume of the active element is filled with pump radiation, i.e., at $\gamma = 1$, ASE will not allow the thin-disk active element to be used as an amplifier. At the same time, if $\beta < 33°$ or $56° < \beta < 66°$, then the sloped surface of the active element leads to ASE attenuation, making it possible to use the thin-disk active element as an amplifier for any value of the pump filling factor $\gamma$.

In addition, from the analysis of the condition for the absence of parasitic lasing, an explicit form of the estimate of the maximum achievable gain coefficient, which is determined by the geometric parameters of the active element, as well as by the pump filling factor, has been obtained. It is shown that for angles $\beta$ for which the sloped surface of the active element does not attenuate ASE, the value of the maximum achievable gain coefficient $G_s^{(\text{max})}$ is determined by the combination $C_{Yb}Rh/R_p$ : the higher $C_{Yb}Rh/R_p$, the higher $G_s^{(\text{max})}$. At the same time, for angles $\beta$ for which the sloped surface leads to ASE attenuation, the value of $G_s^{(\text{max})}$ can be significantly increased at small $\beta$ due to a larger number of reflections from the slope surface of the active element.

Furthermore, in this work, a series of experiments was carried out to measure the dependence of the attained gain coefficient $G_s$ on the duration of the pump radiation pulse for three different geometries of the thin-disk active element. Based on a comparison of the obtained experimental data with the predictions of the theoretical model, it is shown that the proposed model for describing the pumping of a thin-disk active element with sloped surface is in qualitative agreement with the experimental data. Moreover, if the nonuniformity of the pump radiation inside the active element is smaller than 10%, then the theoretically obtained dependences are quantitatively close to the experimental ones.

## Acknowledgment

This work was supported by the Ministry of High Education and Science of the RF by the State Task executed in the IAP RAS (Project No.FFUF-2026-0011).

## Appendix: calculation of the transmission coefficient of an arbitrary ASE ray through the sloped region of the active element

Let us consider a ray of a plane linearly polarized wave at the boundary of the cylinder $\sqrt{x^2 + y^2} = R$ of the thin-disk active element, which can be decomposed into *s*- or *p*-polarized components defined with respect to the plane formed by the direction of the ray and the normal to the upper or lower disk surface. For definiteness, we choose as this surface the lower surface of the disk (with respect to the direction of the incident pump radiation), which corresponds in Fig. 1 to the plane $z = h$. Let the considered ray be directed into the sloped region. This region is bounded by three surfaces. First, by the surface of the cylinder

$$
\begin{aligned}
&\sqrt{x^2 + y^2} = R, \\
&0 \leq z \leq h.
\end{aligned}
\tag{A1}
$$

Second, by the annular region on the rear boundary of the disk:

$$
\begin{aligned}
&R \leq \sqrt{x^2 + y^2} \leq R_{ext}, \\
&z = h.
\end{aligned}
\tag{A2}
$$

Third, by the boundary of the truncated cone:

$$
\begin{aligned}
&\sqrt{x^2 + y^2} = R + z \cdot \text{ctg}(\beta) \\
&R \leq \sqrt{x^2 + y^2} \leq R_{ext}, \\
&0 \leq z \leq h.
\end{aligned}
\tag{A3}
$$

When propagating in the sloped region, this ray can experience a certain sequence of reflections from the boundaries (A2) and (A3), after which it crosses the cylindrical surface (A1) and thereby leaves the sloped region. Here we assume that the reflection from the boundary (A3) is described by the Fresnel formulas, whereas the reflection from the boundary (A2) is specular.

Thus, it is necessary to determine the trajectory of the ray inside the sloped region and to find the direction of the outgoing ray $\vec{k}_{out}$, which crosses the surface (A1), the point of its exit $\vec{r}_{out} = \{x_{out}; y_{out}; z_{out}\}$, where $x_{out}$, $y_{out}$ and $z_{out}$ satisfy (A1), as well as the corresponding intensities of the *s*- and *p*-polarized components, which are defined with respect to the plane formed by the direction of the outgoing ray and the normal to the rear surface of the disk (Fig. 1).

The solution of this problem can be divided into a sequence of steps that correspond to determining the surface from which the ray will be reflected, as well as determining the point of reflection from it and the direction of the reflected ray. In addition, at each reflection it is necessary to determine the amplitudes of the *s*- and *p*-polarizations of the incident plane wave with respect to the corresponding plane of incidence, as well as their reflection coefficients and, as a consequence, the amplitudes of the *s*- and *p*-polarizations of the reflected wave.

Consider an arbitrary ray of a plane linearly polarized wave with an amplitude $\vec{E}_i = \{E_{ix}; E_{iy}; E_{iz}\}$, which starts at some point $\vec{r}_i = \{x_i; y_i; z_i\}$ and is directed along the unit vector $\vec{k}_i = \{k_{ix}; k_{iy}; k_{iz}\}$. Note that the initial point $\vec{r}_i$ and the direction of the ray $\vec{k}_i$ may correspond both to the point of incidence and to the direction of the incident ray at the boundary (A1), and to the point of the previous reflection and the direction of the corresponding reflected ray. Similarly, the components of the vector $\vec{E}_i$ may correspond to the components of the *s*- or *p*-polarization of the incident wave with respect to the plane formed by the direction of the incident ray and the normal to the rear surface of the disk, or to the components of the polarization vector (including the amplitude) of the reflected wave at the previous reflection. First, it is necessary to determine from which surface the next reflection of the ray $\vec{k}_i$ will occur, or whether this ray leaves the sloped region. For this purpose, it is necessary to determine the possible points of reflection from the surfaces (A2) and (A3), as well as the possible point of exit through the surface (A1), and to choose the nearest of them.

We begin with a description of the procedure for finding the possible point of reflection from the sloped side surface (A3). For this purpose, it is necessary to find the intersection of the straight line along the considered ray, which is described by the equation

$$\frac{x - x_i}{k_{ix}} = \frac{y - y_i}{k_{iy}} = \frac{z - z_i}{k_{iz}}, \tag{A4}$$

with the sloped surface (A3). Expressing $x$ and $y$ from (A4) and substituting them into the first equality of (A3), we obtain the equations for the coordinates of the expected point of reflection $\vec{r}_r = \{x_r; y_r; z_r\}$:

$$\begin{aligned}
& x_r = x_i + \frac{k_{ix}}{k_{iz}}(z_r - z_i), \\
& y_r = y_i + \frac{k_{iy}}{k_{iz}}(z_r - z_i), \\
& \left[\frac{k_{ix}^2 + k_{iy}^2}{k_{iz}^2} - \text{ctg}^2(\beta)\right](z_r - z_i)^2 + \\
& \quad + 2\left\{\frac{k_{ix}x_i + k_{iy}y_i}{k_{iz}} + \left[R + R_{sc} - z_i\text{ctg}(\alpha)\right]\text{ctg}(\beta)\right\}(z_r - z_i) + \\
& \qquad + x_i^2 + y_i^2 - \left[R + R_{sc} - z_i\text{ctg}(\beta)\right]^2 = 0.
\end{aligned} \tag{A5}$$

The solution of this system yields, in the general case, two possible points of reflection $\vec{r}_{r,1}$ and $\vec{r}_{r,2}$, which correspond to the points of intersection with the surface of the cone unbounded by the inequalities in (A3), when moving along the straight line (A4) along and against the direction of the ray $\vec{k}_i$. In this case, the suitable one is the point corresponding to motion along the straight line in the direction of the ray within the boundary of the slope surface. Thus, the coordinates of the possible point of reflection from the surface (A3) should satisfy the inequalities in (A3), as well as the inequality

$$\vec{k}_i \cdot (\vec{r}_r - \vec{r}_i) > 0. \tag{A6}$$

In a similar way, one can determine the coordinates of the possible point of exit of the ray into the inner region of the thin-disk active element $\vec{r}_{out} = \{x_{out}; y_{out}; z_{out}\}$. For this purpose, it is necessary to find the intersection of the straight line (A4) with the cylindrical surface (A1) by solving the following system of equations:

$$\begin{aligned}
& x_{out} = x_i + \frac{k_{ix}}{k_{iz}}(z_{out} - z_i), \\
& y_{out} = y_i + \frac{k_{iy}}{k_{iz}}(z_{out} - z_i), \\
& \frac{k_{ix}^2 + k_{iy}^2}{k_{iz}^2}(z_{out} - z_i)^2 + 2\frac{k_{ix}x_i + k_{iy}y_i}{k_{iz}}(z_{out} - z_i) + x_i^2 + y_i^2 - R^2 = 0.
\end{aligned} \tag{A7}$$

If the discriminant of the latter quadratic equation is greater than zero, then there exist two possible points of exit $\vec{r}_{out}^{(1)}$ and $\vec{r}_{out}^{(2)}$, corresponding to the intersection of the straight line (A4) with an infinite cylinder of radius $R$ (the first equation in (A1)). Therefore, among $\vec{r}_{out}^{(1)}$ and $\vec{r}_{out}^{(2)}$, the exit point is the one that (a) is closer to the initial point of the ray $\vec{r}_i$, (b) satisfies the inequality in (A1), and (c) satisfies the inequality $\vec{k}_i \cdot (\vec{r}_{out} - \vec{r}_i) > 0$. If the discriminant equals zero, then the solution of system (A7) corresponds to the point of tangency of the straight line with the surface of the cylinder, which can be interpreted as the point of exit from the sloped region with an almost immediate re-entry into it. If the discriminant is less than zero, then there is no exit point.

Finally, the coordinates of the possible point of reflection from the annular region on the rear boundary of the disk (A2) satisfy the following system:

$$\begin{aligned}
& z_r = 0, \\
& x_r = x_i - \frac{k_{ix}}{k_{iz}} z_i, \\
& y_r = y_i - \frac{k_{iy}}{k_{iz}} z_i, \\
& \vec{k}_i \cdot (\vec{r}_r - \vec{r}_i) > 0, \\
& R \le \sqrt{x_r^2 + y_r^2} \le R + R_{sc}.
\end{aligned} \tag{A8}$$

Thus, as a result of solving problem (A5) taking into account the condition (A6) and the inequalities in (A3), problem (A7) with the corresponding conditions, and problem (A8), one obtains, in the general case, the coordinates of three points — two possible points of reflection and one possible point of exit. Then it is necessary to choose one of them from the condition of the minimum distance to the point $\vec{r}_i$. As a result, if the obtained point corresponds to one of the points of reflection, then the coordinates of this point will be used as the initial point of the ray at the next iteration, whereas its direction will be determined by the direction of the reflected ray at the current iteration, which is given by the unit vector:

$$\vec{k}_r = \vec{k}_i - 2(\vec{k}_i \cdot \vec{n}_r)\vec{n}_r, \tag{A9}$$

where $\vec{n}_r$ is the normal to the corresponding surface (A2) or (A3) at the point of reflection $\vec{r}_r$, which is determined as $\vec{n}_r = \left(\nabla F / |\nabla F|\right)\big|_{\{x_r, y_r, z_r\}}$, where $F = F(x,y,z) = 0$ is the implicit form of the function of the reflecting surface. For the reflecting surfaces under consideration, the components of the normal vector are given by the expressions

$$
\begin{gathered}
\vec{n}_r = \sin(\alpha) \left\{ \frac{x_r}{\sqrt{x_r^2 + y_r^2}}; \frac{y_r}{\sqrt{x_r^2 + y_r^2}}; -\operatorname{ctg}(\beta) \right\} \text{ for the surface (A3)}, \\
\vec{n}_r = \{0; 0; 1\} \text{ for the surface (A2)}.
\end{gathered}
\tag{A10}
$$

If, however, the obtained point corresponds to the point of exit $\vec{r}_{out}$, then the sequence of iterations terminates, and the direction of the outgoing ray coincides with the direction of the incident ray at the current iteration, i.e. $\vec{k}_{out} = \vec{k}_i$.

Further, the transformation of the vector $\vec{E}_i$ upon reflection from the surfaces (A2) and (A3) is conveniently performed by decomposing it into two components, one of which lies in the plane of incidence and the other is perpendicular to it, i.e. the corresponding *p*- and *s*-polarizations, respectively:

$$
\vec{E}_i = E_i^{(s)} \vec{s}_i + E_i^{(p)} \vec{p}_i, \tag{A11}
$$

where $\vec{s}_i = \left[\vec{k}_i \times \vec{n}_r\right] / \left|\left[\vec{k}_i \times \vec{n}_r\right]\right|$ is the unit vector of the *s*-polarization direction with respect to the plane of incidence formed by the ray vector $\vec{k}_i$ and the normal at the point of reflection $\vec{n}_r$; $\vec{p}_i = \left[\vec{s}_i \times \vec{k}_i\right] / \left|\left[\vec{s}_i \times \vec{k}_i\right]\right|$ is the unit vector of the *p*-polarization direction; $E_i^{(s)} = \left(\vec{s}_i \cdot \vec{E}_i\right)$, $E_i^{(p)} = \left(\vec{p}_i \cdot \vec{E}_i\right)$.

Consider the reflection from the slope surface (A3). In this case, upon reflection, a part of the energy of the ray is reflected, while the other part leaves outward as a result of refraction, which is described by the Fresnel formulas. Then the amplitude vector of the reflected wave is determined by the expression:

$$
\vec{E}_r = E_r^{(s)} \vec{s}_r + E_r^{(p)} \vec{p}_r, \tag{A12}
$$

where $\vec{s}_r = \vec{s}_i$ is the unit vector of the *s*-polarization direction of the reflected ray, $\vec{p}_r = \left[\vec{s}_r \times \vec{k}_r\right] / \left|\left[\vec{s}_r \times \vec{k}_r\right]\right|$ is the unit vector of the *p*-polarization direction of the reflected ray, and the amplitudes of the components are determined by the expressions

$$
\begin{aligned}
E_r^{(s)} &= E_i^{(s)} \cdot \frac{n_d \cos(\varphi) - n_0 \cos(\psi)}{n_d \cos(\varphi) + n_0 \cos(\psi)} = -E_i^{(s)} \cdot \frac{\sin(\varphi - \psi)}{\sin(\varphi + \psi)}, \\
E_r^{(p)} &= E_i^{(p)} \cdot \frac{n_0 \cos(\varphi) - n_d \cos(\psi)}{n_0 \cos(\varphi) + n_d \cos(\psi)} = E_i^{(p)} \cdot \frac{\operatorname{tg}(\varphi - \psi)}{\operatorname{tg}(\varphi + \psi)},
\end{aligned}
\tag{A13}
$$

where $n_d = 1.82$ is the refractive index of the $Yb^{3+}$:YAG, $n_0 = 1$ is the refractive index of the surrounding medium (air), $\varphi$ is the angle of incidence/reflection, $\cos(\varphi) = \left(\vec{k}_i \cdot \vec{n}_r\right)$, $\psi$ is the angle of refraction, $n_d \sin(\varphi) = n_0 \sin(\psi)$.

If, however, the reflection occurs from the annular region (A2) on the rear mirror boundary of the disk, then the expressions (A12) for $\vec{E}_r$ and for the unit vectors of the components remain the same upon the corresponding replacement of the normal vector, whereas the amplitudes of the *s*- and *p*-components will be determined by the Fresnel formulas for the case of total reflection at $n_0 = \infty$:

$$\begin{aligned} E_r^{(s)} &= -E_i^{(s)}, \\ E_r^{(p)} &= E_i^{(p)}. \end{aligned} \tag{A14}$$

If, however, the ray turns out to leave the sloped region, i.e. $\vec{k}_{out} = \vec{k}_i$, then the amplitude vector of the outgoing wave will be equal to the amplitude vector of the “incident” ray, i.e. $\vec{E}_{out} = \vec{E}_i$. But since inside the active region of the disk the *s*- and *p*- components are defined with respect to the plane $z = h$, it is necessary to decompose the vector $\vec{E}_{out}$ into these components:

$$\vec{E}_{out} = E_{out}^{(s)} \vec{s}_{out} + E_{out}^{(p)} \vec{p}_{out}, \tag{A15}$$

where $\vec{s}_{out} = \left[ \vec{k}_{out} \times \vec{n}_0 \right] / \left| \left[ \vec{k}_{out} \times \vec{n}_0 \right] \right|$, $\vec{p}_{out} = \left[ \vec{s}_{out} \times \vec{k}_{out} \right] / \left| \left[ \vec{s}_{out} \times \vec{k}_{out} \right] \right|$, $\vec{n}_0 = \{0; 0; 1\}$ is the unit vector of the normal to the plane $z = h$, $E_{out}^{(s)} = (\vec{s}_{out} \cdot \vec{E}_{out})$, $E_{out}^{(p)} = (\vec{p}_{out} \cdot \vec{E}_{out})$.

Finally, we note that, due to spontaneous emission, the *s*- and *p*- components of the initial amplitude vector of the ray incident into the sloped region $\vec{E}_{i,0}$ are independent of each other in the sense that there is a random phase difference $\Delta\phi_0$ between them: $\vec{E}_{i,0} = E_{i,0}^{(s)} \vec{s}_0 + E_{i,0}^{(p)} e^{i\Delta\phi_0} \vec{p}_0$. Therefore, the above procedure for transforming the wave amplitude vector should be carried out independently for each component of the *s*- and *p*-polarization of the incident ray, after which, having separated the *s*- and *p*- components from the corresponding output amplitude vectors, one should sum their intensities.

Further, the transmission coefficient of the sloped region used in this work was calculated as follows:

$$K_{SC} = \frac{I_{out}^{(s)} + I_{out}^{(p)}}{I_{in}^{(s)} + I_{in}^{(p)}}, \tag{A16}$$

where, in accordance with the procedure described above, $I_{out}^{(s)}$ is the intensity of the initially *s*-polarized ray with an amplitude $\sim \sqrt{I_{in}^{(s)}}$, which has passed through the sloped region, while $I_{out}^{(p)}$ is the intensity of the initially *p*-polarized ray with an amplitude $\sim \sqrt{I_{in}^{(p)}}$, which has passed through the sloped region. Thus, the definition of the transmission coefficient of a ray through the sloped region used in the present work is averaged over polarization.

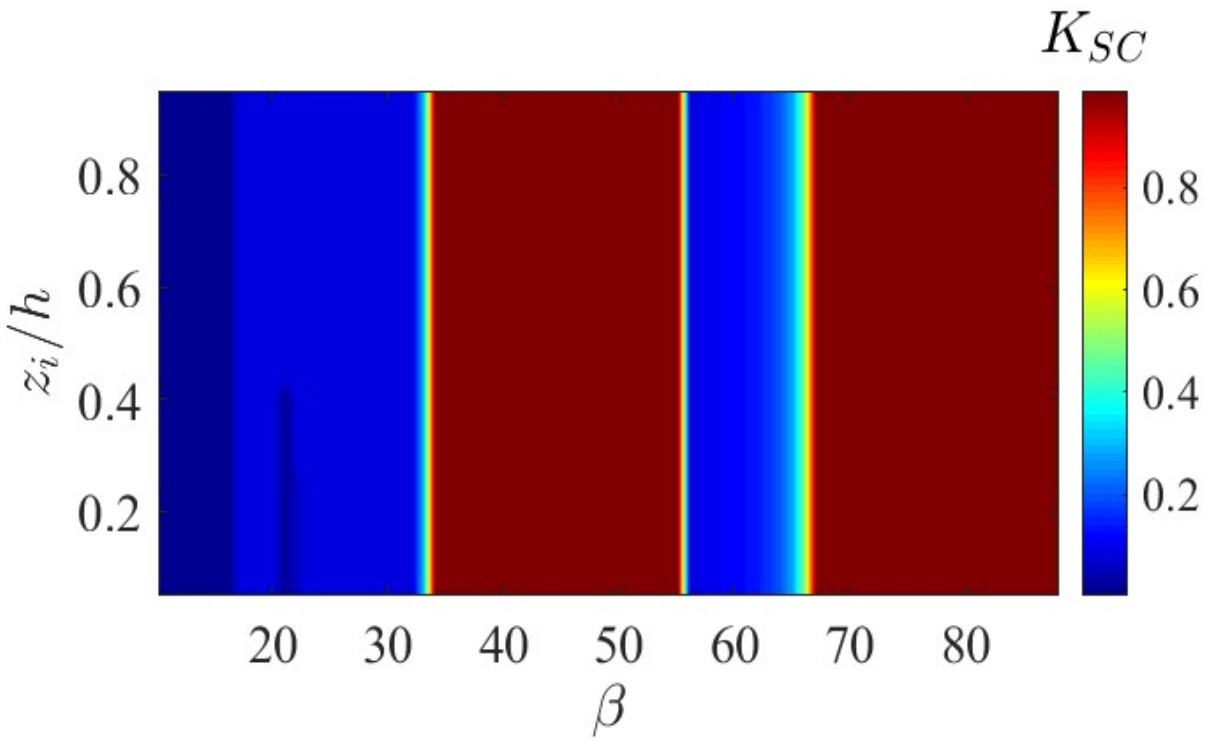

Fig. A1. The transmission coefficient of the most unfavorable ASE ray, $K_{SC}$, propagating at an angle $\alpha$ (see the solid purple line in Fig. 2), as a function of the slope angle $\beta$ and of the coordinate $z_i$ of the point at which the ray enters the sloped region of the thin-disk active element of thickness $h$.

Fig. A1 shows the dependence of $K_{SC}$ on the base angle of the sloped surface $\beta$ and on the coordinate of the entry point $z_i$ of the most unfavorable ASE ray propagating inside the cylinder of radius $R$ of the thin-disk active element at an angle $\alpha$, which depends on $\beta$ (see the solid purple line in Fig. 2). It can be seen that for almost all angles $\beta$ the value of $K_{SC}$ does not depend on $z_i$. The exception is a narrow region in the vicinity of $\beta = 21°$, where the value of $K_{SC}$ changes abruptly from 0.02 to 0.08 in the vicinity of $z_i/h \approx 0.4$. Therefore, in the calculations presented in this work we neglect the dependence of $K_{SC}$ on $z_i$, and in calculating $K_{SC}$ we assume that $z_i = h/2$.